\documentclass[conference]{IEEEtran}
\IEEEoverridecommandlockouts

\usepackage{cite}
\usepackage{amsmath,amssymb,amsfonts,amsthm}
\usepackage{algorithm}
\usepackage{algpseudocode}
\usepackage{graphicx}
\usepackage{booktabs}
\usepackage{textcomp}
\usepackage{xcolor}
\usepackage{pgfplots}
\pgfplotsset{compat=1.16}
\usetikzlibrary{arrows.meta,decorations.pathreplacing}

\newtheorem{theorem}{Theorem}
\newtheorem{lemma}{Lemma}
\newtheorem{proposition}{Proposition}

\newcommand{\CVR}{\mathrm{CVR}}
\newcommand{\E}{\mathbb{E}}
\newcommand{\sgn}{\operatorname{sgn}}

\begin{document}

\title{Load Impedance Identification from Substation Voltage and Current Variance for Conservation Voltage Reduction%
\thanks{The authors express their gratitude to the funding provided to support this study from the National Science Foundation (NSF) under the programs i) EPSCoR RII Track-2, grant number OIA-2119691 and ii) Industry/University Cooperative Research Center (I/UCRC) on Grid-Connected Advanced Power Electronic Systems (GRAPES) through NSF GRAPES Phase III, grant number 1939144. The findings and opinions expressed in this article are those of the authors only and do not necessarily reflect the views of the sponsors.}}

\author{\IEEEauthorblockN{Muthanna Al-Sarray and Roy A. McCann}
\IEEEauthorblockA{\textit{Department of Electrical Engineering and Computer Science} \\
\textit{University of Arkansas}\\
Fayetteville, AR, USA}
}

\maketitle

\begin{abstract}
The demand reduction obtained from conservation voltage reduction (CVR) depends on the voltage sensitivity of the load when the voltage is lowered, but utilities commonly plan CVR with a fixed CVR factor. This paper derives conditions under which the 5-minute bus voltage, current, real power and reactive power recorded by a substation meter identify that sensitivity. The normalized slope $\kappa$ of current against voltage gives the CVR factor, $\CVR_P=1+\kappa$. The equivalent load impedance is shown to equal the signed square root of the ratio of voltage variance to current variance when the variation originates on the supply side. A positive value indicates an impedance load that responds to CVR, an unbounded value a constant-current load with moderate response, and a negative value a load that tends to constant power and responds weakly. When demand drives the variation, the same ratio returns the source impedance with a negative sign. The method is applied to three months of data from a distribution substation, supplied by a utility provider affiliated with the GRAPES Center, that include 17 scheduled tap-changer reductions of about 4\,\%. Six tests in early April gave a mean $\CVR_P$ of 1.15 and eleven in May and June gave 0.37 (95\,\% confidence interval 0.21--0.53). For the latter, the variance ratio gives $\kappa=-0.61$ and an instrumental-variable estimator $-0.68$. Forecasts from tests in the preceding 30 days averaged 0.15\,MW in May and June, equal to the measured mean, whereas a fixed factor of 0.8 gave 0.33\,MW.
\end{abstract}


\section{Introduction}
Conservation voltage reduction lowers the service voltage within the ANSI C84.1 range \cite{ansi} to reduce peak demand and energy consumption. Its benefit is expressed by the CVR factor, the percentage change in real power per percentage change in voltage \cite{wang2014,kirshner1990,kennedy1991}. Reported field values range from below 0.5 to above 1.0 \cite{wang2014,diaz2013,schneider2010,shim2017} because the factor depends on load composition. Resistive loads behave as constant impedance, whereas electronically regulated loads approach constant power \cite{bokhari2014,arif2018}. Composition changes with hour, weekday and season, so a fixed factor can misstate the reduction available at the system peak.

CVR assessment methods are commonly grouped into comparison-based, regression-based, synthesis-based and simulation-based approaches \cite{wang2014}. Comparison and regression methods need a control group or a load model with weather inputs, and synthesis methods need appliance-level data. The approach taken here uses the voltage steps of a load tap changer (LTC) and requires only archived 5-minute meter data. It separates steps scheduled by the operator from steps that the LTC takes in response to load, a distinction that affects the estimated factor.

Recent artificial intelligence and planning methods can extend the use of CVR. Transformer-based models now locate and size photovoltaic (PV) installations from aerial imagery \cite{s3former} and detect obstructions on panel surfaces \cite{solarformer}. PV inventories of this kind can help separate behind-the-meter generation from native load, which is needed to interpret net-load sensitivity on feeders with residential and commercial solar. Lower feeder voltage in turn leaves more margin for the voltage rise caused by PV export, so CVR and solar adoption can be planned together. Fuzzy Bayesian networks have been applied to power grid risk assessment \cite{mahmood2025} and offer a means of including CVR forecast uncertainty in operating decisions.

At the transmission level, a forecastable demand reduction can supplement grid-enhancing technologies (GETs) such as dynamic line rating and power flow control. It can also be represented in expansion planning studies, which now consider unified power flow controllers \cite{ahanch2023}, hybrid ac/HVDC networks with PV generation \cite{ahanch2024}, bulk data centers \cite{ahanch2025} and voltage security constraints \cite{ahanch2026}. The interface to dc systems is relevant to CVR itself. A load supplied through a regulated ac/dc converter draws nearly constant power, so growth in dc loads is expected to lower the CVR factor and increases the need to track it.

Power-electronic voltage regulators at the distribution transformer can command small, fast voltage changes, but their use for demand control requires an updated forecast of the response. The analysis builds on the impedance-correlation concept developed earlier for synchrophasor estimation of the bus admittance matrix \cite{saadeh2017}. The contributions are as follows:
\begin{enumerate}
\item The relation $\CVR_P=1+\kappa$ between the $V$--$I$ slope and the CVR factor, and a load classification by its sign.
\item A theorem giving the load impedance as the ratio of voltage variance to current variance, with the condition under which it holds and the quantity measured when it does not.
\item An instrumental-variable (IV) estimator for tap-changer steps, with its asymptotic bias when the steps respond to load.
\item A field evaluation in which forecasts from earlier measurements are compared with the reduction measured in 17 scheduled tests.
\end{enumerate}

\section{Load Sensitivity and Incremental Impedance}
\subsection{Measurements and ZIP Model}
At 5-minute interval $k$ the meter reports the phase-averaged line-to-neutral voltage $V_k$, line current $I_k$, three-phase real power $P_k$ and reactive power $Q_k$. With $S=3VI=\sqrt{P^2+Q^2}$, the active and reactive current components are $I_p=P/(3V)$ and $I_q=Q/(3V)$. Around an operating point $(V_0,P_0,Q_0)$, with $\nu=V/V_0$,
\begin{align}
P(V)&=P_0\left(\alpha_Z\nu^2+\alpha_I\nu+\alpha_P\right),\label{eq:zipP}\\
Q(V)&=Q_0\left(\beta_Z\nu^2+\beta_I\nu+\beta_P\right),\label{eq:zipQ}
\end{align}
where each set of coefficients sums to one \cite{ieeetf1993,arif2018}. The CVR factors are the logarithmic sensitivities at $V_0$,
\begin{equation}
\begin{aligned}
\CVR_P&=\partial\ln P/\partial\ln V=2\alpha_Z+\alpha_I,\\
\CVR_Q&=\partial\ln Q/\partial\ln V=2\beta_Z+\beta_I.
\end{aligned} \label{eq:cvrdef}
\end{equation}
Let $Z_0=V_0/I_{p0}$ denote the static load impedance and $Z_d=(\partial I_p/\partial V)^{-1}$ the incremental impedance. The normalized slope of current against voltage is
\begin{equation}
\kappa_p \triangleq \frac{\partial \ln I_p}{\partial \ln V}=\frac{Z_0}{Z_d}, \label{eq:kappa}
\end{equation}
and $\kappa_q\triangleq\partial\ln I_q/\partial\ln V=\CVR_Q-1$ is defined in the same way.

\subsection{CVR Factor and Load Classification}
\begin{lemma}[Slope and CVR factor]\label{lem:kappa}
For the load \eqref{eq:zipP}, $\kappa_p=\alpha_Z-\alpha_P$ and
\begin{equation}
\CVR_P = 1+\kappa_p. \label{eq:cvrk}
\end{equation}
\end{lemma}
\begin{proof}
From \eqref{eq:zipP}, $I_p=I_{p0}(\alpha_Z\nu+\alpha_I+\alpha_P\nu^{-1})$, whose derivative at $\nu=1$ is $I_{p0}(\alpha_Z-\alpha_P)$. Substituting $\alpha_I=1-\alpha_Z-\alpha_P$ in \eqref{eq:cvrdef} gives $\CVR_P=1+\alpha_Z-\alpha_P$.
\end{proof}

\begin{theorem}[Classification]\label{thm:class}
If the coefficients in \eqref{eq:zipP} are nonnegative, then $\kappa_p\in[-1,1]$ and:
\begin{enumerate}
\item $\kappa_p>0$ if and only if $Z_d>0$, and $1<\CVR_P\le2$. The load behaves as an impedance and is responsive to CVR. $\CVR_P=2$ only for constant impedance, for which $Z_d=Z_0$.
\item $\kappa_p=0$ if and only if $|Z_d|=\infty$, and $\CVR_P=1$. The load behaves as a constant current and is moderately responsive.
\item $\kappa_p<0$ if and only if $Z_d<0$, and $0\le\CVR_P<1$. The load has a negative incremental impedance and is weakly responsive. $\CVR_P=0$ only for constant power, for which $Z_d=-Z_0$ and the load is unresponsive.
\end{enumerate}
\end{theorem}
\begin{proof}
On the unit simplex, $\alpha_Z-\alpha_P$ lies in $[-1,1]$ and reaches the limits only at the constant-impedance and constant-power vertices. The statements follow from \eqref{eq:cvrk} and $Z_d=Z_0/\kappa_p$ with $Z_0>0$.
\end{proof}

\begin{figure}[t]
\centering
\begin{tikzpicture}
\begin{axis}[width=\columnwidth,height=3.7cm,axis lines=middle,
 xlabel={$\delta v$},ylabel={$\delta i$},xmin=-1.1,xmax=1.4,ymin=-1.1,ymax=1.1,
 xtick=\empty,ytick=\empty,clip=false,
 xlabel style={anchor=north east},ylabel style={anchor=north west},
 every axis plot/.style={thick}]
\addplot[color=blue!70!black,domain=-1:0.55]{x};
\addplot[color=green!45!black,domain=-1:0.55]{0};
\addplot[color=red!75!black,domain=-1:0.55]{-x};
\addplot[color=gray,dashed,domain=-0.18:0.18]{-6*x};
\node[font=\scriptsize,color=blue!70!black,anchor=west] at (axis cs:0.57,0.60) {Z: $\kappa=+1$, $\CVR_P=2$};
\node[font=\scriptsize,color=green!45!black,anchor=west] at (axis cs:0.57,0.21) {I: $\kappa=0$, $\CVR_P=1$};
\node[font=\scriptsize,color=red!75!black,anchor=west] at (axis cs:0.57,-0.55) {P: $\kappa=-1$, $\CVR_P=0$};
\node[font=\scriptsize,color=gray,anchor=west] at (axis cs:0.24,-0.97) {source line, slope $-Z_0/z_s$};
\end{axis}
\end{tikzpicture}
\caption{Normalized incremental $V$--$I$ characteristics for constant-impedance (Z), constant-current (I) and constant-power (P) loads. The dashed line is the characteristic traced by demand changes (Proposition~\ref{prop:src}).}
\label{fig:concept}
\end{figure}
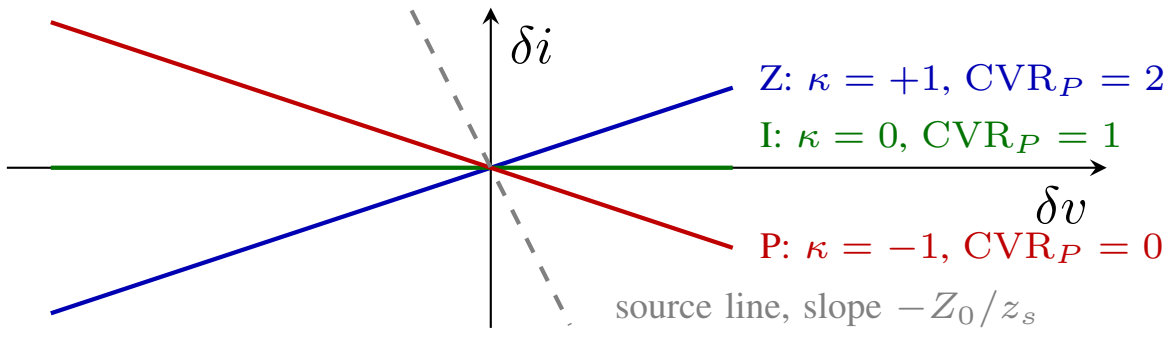

The three classes are shown in Fig.~\ref{fig:concept}. If a ZIP fit returns negative coefficients, \eqref{eq:cvrk} still holds and only the bounds are lost. Small voltage changes identify $\alpha_Z-\alpha_P$ but not the separate coefficients, so an equal mix of constant impedance and constant power cannot be distinguished from constant current. For a relative voltage reduction $u$, \eqref{eq:zipP} gives $1-P/P_0=\CVR_P\,u-\alpha_Zu^2$. The linear prediction $\CVR_P\,u$ is then in error by at most $u^2$, or 0.16\,\% of $P_0$ at $u=4\,\%$.

The meter records the current magnitude $I$ rather than $I_p$. The relation between the two requires $P$ and $Q$.
\begin{lemma}[Line-current slope]\label{lem:pf}
With $\cos^2\!\phi=P^2/S^2$ and $\sin^2\!\phi=Q^2/S^2$,
\begin{equation}
\kappa_I\triangleq\frac{\partial\ln I}{\partial\ln V}=\cos^2\!\phi\;\kappa_p+\sin^2\!\phi\;\kappa_q. \label{eq:kI}
\end{equation}
\end{lemma}
\begin{proof}
Differentiate $\ln I=\tfrac12\ln(P^2+Q^2)-\ln V-\ln 3$ with respect to $\ln V$ and use $\cos^2\!\phi+\sin^2\!\phi=1$.
\end{proof}
The voltage and current alone therefore classify the load only at high power factor. When reactive flow is appreciable, for example with capacitor banks ($\CVR_Q=2$), $\CVR_P$ is estimated from $P$ directly.

\section{Identification from 5-Minute Data}
\subsection{Coupled Source--Load Model}
\begin{figure}[t]
\centering
\resizebox{\columnwidth}{!}{
\begin{tikzpicture}[x=1cm,y=1cm,line width=0.5pt,font=\footnotesize,>={Stealth[length=1.6mm]},
  cb/.style={draw,fill=white,minimum size=2.2mm,inner sep=0pt},
  imp/.style={draw,fill=white,inner sep=0pt},
  dot/.style={circle,fill,inner sep=0pt,minimum size=1.1mm}]
\draw (0.63,0)--(1.35,0) (2.00,0)--(4.40,0) (5.05,0)--(8.05,0);
\draw (0.35,0) circle (0.28) node {G};
\node[cb] at (0.97,0) {};
\draw (1.55,0) circle (0.2) (1.80,0) circle (0.2);
\node[cb] at (2.30,0) {};
\node[cb] at (4.05,0) {};
\draw (4.60,0) circle (0.2) (4.85,0) circle (0.2);
\draw[->] (4.42,-0.33)--(5.06,0.36);
\node[above] at (0.35,0.36) {Source};
\node[above] at (0.97,0.10) {CB};
\node[above] at (1.68,0.20) {$T_1$};
\node[above] at (3.17,0.12) {Transmission line};
\node[above] at (4.62,0.26) {$T_2$};
\node[below] at (4.32,-0.24) {LTC};
\draw[line width=1.6pt] (5.60,-0.5)--(5.60,0.5);
\node[below,align=center] at (5.60,-0.48) {Substation bus};
\draw (6.08,0) circle (0.11);
\node[below] at (6.10,-0.07) {CT};
\node[cb] at (6.62,0) {};
\draw[->] (8.05,0)--(8.30,0);
\node[above] at (8.12,0.06) {Load};
\node[dot] at (7.35,0) {};
\draw (7.35,0)--(7.35,-0.24) (7.19,-0.24)--(7.51,-0.24) (7.19,-0.32)--(7.51,-0.32) (7.35,-0.32)--(7.35,-0.50);
\draw (7.22,-0.50)--(7.48,-0.50) (7.27,-0.55)--(7.43,-0.55) (7.32,-0.60)--(7.38,-0.60);
\node[right] at (7.48,-0.34) {Capacitor};
\node[draw,align=center,inner sep=2.5pt,minimum width=2.2cm] (M) at (5.95,1.45) {Meter: $V,I,P,Q$};
\draw[densely dashed,->] (5.60,0.5)--(5.60,1.22) node[midway,left] {$V$};
\draw[densely dashed,->] (6.08,0.11)--(6.08,1.22) node[pos=0.55,right] {$I$};
\draw[decorate,decoration={brace,mirror,amplitude=4pt}] (0.05,-1.0)--(5.52,-1.0) node[midway,below=4pt] {Source side: $\delta E$, $z_s$};
\draw[decorate,decoration={brace,mirror,amplitude=4pt}] (5.68,-1.0)--(8.75,-1.0) node[midway,below=4pt] {Load side: $Z_d$, $\varepsilon$};
\node at (0.25,1.45) {(a)};
\begin{scope}[yshift=-3.75cm]
\draw (0.60,0)--(8.05,0) (0.60,1.6)--(8.05,1.6) (0.60,0)--(0.60,1.6) (6.95,0)--(6.95,1.6) (8.05,0)--(8.05,1.6);
\draw[fill=white] (0.60,0.8) circle (0.28);
\node[font=\scriptsize] at (0.60,0.93) {$+$};
\node[font=\scriptsize] at (0.60,0.66) {$-$};
\node[right] at (0.90,0.8) {$\delta E$};
\node[imp,minimum width=1.3cm,minimum height=0.42cm] at (2.95,1.6) {$z_s$};
\node[below,align=center] at (2.95,1.38) {generator, $T_1$, line, $T_2$};
\node[dot] at (5.60,1.6) {};
\node[dot] at (5.60,0) {};
\node[above] at (5.45,1.62) {Bus};
\draw[<->,densely dashed] (5.60,0.10)--(5.60,1.50) node[midway,left] {$\delta V$};
\draw[->,line width=0.9pt] (5.95,1.6)--(6.45,1.6) node[midway,above] {$\delta I$};
\node[imp,minimum width=0.32cm,minimum height=0.8cm] at (6.95,0.8) {};
\node[left] at (6.80,0.8) {$Z_d$};
\draw[fill=white] (8.05,0.8) circle (0.28);
\draw[->] (8.05,1.0)--(8.05,0.6);
\node[left] at (7.80,0.8) {$\varepsilon$};
\node at (0.25,1.95) {(b)};
\end{scope}
\end{tikzpicture}%
}
\caption{(a) One-line diagram with the meter location. CB: circuit breaker; LTC: load tap changer; CT: current transformer. (b) Equivalent circuit for deviations from the baseline, with source impedance $z_s$, load impedance $Z_d$ and demand change $\varepsilon$.}
\label{fig:oneline}
\end{figure}
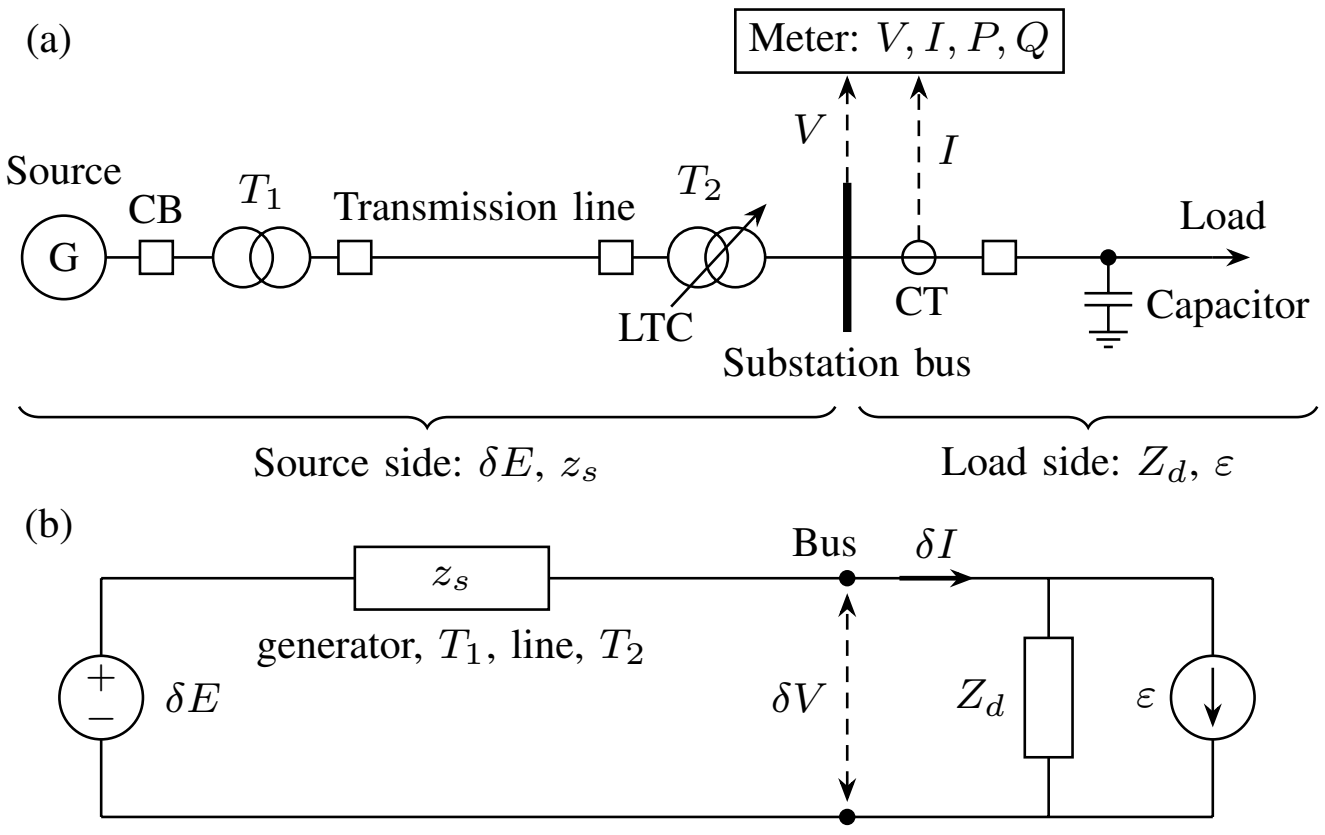

Fig.~\ref{fig:oneline}(a) shows the location of the measurements. The meter records the voltage of the substation bus and the current delivered to the load, so the bus divides the system into a source side (generation, transformers $T_1$ and $T_2$, and transmission line) and a load side (feeders, capacitor banks and customer loads).

Let $\delta V$ and $\delta I$ denote deviations of the bus voltage and current from a baseline, such as the mean for the same 5-minute slot of the day. Fig.~\ref{fig:oneline}(b) is the equivalent circuit for these deviations. The source side is reduced to a voltage $\delta E$ behind a single impedance $z_s$, referred to the bus voltage. The load side is reduced to the incremental impedance $Z_d$ in parallel with a current $\varepsilon$, which represents changes in demand that are not caused by voltage. The current equation at the bus and the voltage equation of the source branch are
\begin{align}
\delta I_k&=g\,\delta V_k+\varepsilon_k, \qquad g=1/Z_d=\kappa/Z_0,\label{eq:load}\\
\delta V_k&=\delta E_k-z_s\,\delta I_k,\label{eq:src}
\end{align}
where $\varepsilon_k$ (variance $\sigma_\varepsilon^2$) arises from appliance switching and weather, $\delta E_k$ (variance $\sigma_E^2$) arises from the transmission voltage and the tap operations of $T_2$, and $z_s>0$ is the effective source impedance for voltage magnitude.

The circuit shows why the origin of a variation determines what the meter identifies. If only $\delta E$ varies, the source branch acts as a supply to $Z_d$, and the bus quantities satisfy $\delta V/\delta I=Z_d$. If only $\varepsilon$ varies, the added load current flows through $z_s$ and lowers the bus voltage, so that $\delta V/\delta I=-z_s$ for any value of $Z_d$. Both are present in recorded data. Solving \eqref{eq:load} and \eqref{eq:src} for the two excitations together,
\begin{equation}
\delta V=\frac{\delta E-z_s\varepsilon}{1+z_sg},\qquad \delta I=\frac{g\,\delta E+\varepsilon}{1+z_sg}, \label{eq:solve}
\end{equation}
which requires $1+z_sg>0$. For a constant-power load this condition is $z_s<Z_0$, the impedance-matching limit used in \cite{saadeh2017}. If $\E[\delta E_k\varepsilon_k]=0$, the second moments are
\begin{align}
\Sigma_{VV}&=\frac{\sigma_E^2+z_s^2\sigma_\varepsilon^2}{(1+z_sg)^2},\qquad
\Sigma_{II}=\frac{g^2\sigma_E^2+\sigma_\varepsilon^2}{(1+z_sg)^2},\nonumber\\
\Sigma_{VI}&=\frac{g\,\sigma_E^2-z_s\sigma_\varepsilon^2}{(1+z_sg)^2}. \label{eq:moments}
\end{align}

\subsection{Impedance as a Variance Ratio}
Consider two sets of intervals and let $\Delta\Sigma$ denote the difference in second moments between them.
\begin{theorem}[Variance-ratio impedance]\label{thm:vr}
If the two sets differ in supply-side variance $\sigma_E^2$ and have equal demand variance $\sigma_\varepsilon^2$, then
\begin{equation}
\begin{aligned}
Z_d^2&=\Delta\Sigma_{VV}/\Delta\Sigma_{II},\\
Z_d&=\sgn(\Delta\Sigma_{VI})\sqrt{\Delta\Sigma_{VV}/\Delta\Sigma_{II}}=\Delta\Sigma_{VV}/\Delta\Sigma_{VI}
\end{aligned} \label{eq:vr}
\end{equation}
for any $z_s$ and any $\sigma_\varepsilon^2$, with $g\neq0$. If $g=0$, then $\Delta\Sigma_{II}=\Delta\Sigma_{VI}=0$ and $|Z_d|$ is unbounded. The total moments satisfy \eqref{eq:vr} in the limit $\sigma_\varepsilon^2\to0$.
\end{theorem}
\begin{proof}
Let $\sigma_E^2$ differ by $D\neq0$. From \eqref{eq:moments}, $\Delta\Sigma_{VV}$, $\Delta\Sigma_{II}$ and $\Delta\Sigma_{VI}$ equal $D/(1+z_sg)^2$ multiplied by $1$, $g^2$ and $g$. The terms in $\sigma_\varepsilon^2$ cancel. The ratios give $1/g^2=Z_d^2$ and $1/g=Z_d$.
\end{proof}

As the supply-side variance changes, the point $(\Sigma_{II},\Sigma_{VV})$ moves along a straight line of slope $Z_d^2$. Variances are nonnegative, so this slope gives only the magnitude of the impedance, and the sign is supplied by the covariance. Combined with Theorem~\ref{thm:class}, a positive signed ratio identifies an impedance load that is responsive to CVR, a negative ratio a load that tends to constant power, and an unbounded ratio a constant-current load. At high power factor the CVR factor is $1+Z_0/Z_d$.

\begin{proposition}[Demand-driven variation]\label{prop:src}
If the two sets differ in demand variance and have equal supply-side variance, then
\begin{equation}
\Delta\Sigma_{VV}/\Delta\Sigma_{II}=z_s^2,\qquad \Delta\Sigma_{VV}/\Delta\Sigma_{VI}=-z_s. \label{eq:src2}
\end{equation}
For the total moments, with $\lambda=z_s^2\sigma_\varepsilon^2/\sigma_E^2$, the regression slope of $\delta I$ on $\delta V$ is
\begin{equation}
m_{I|V}=\frac{\Sigma_{VI}}{\Sigma_{VV}}=\frac{g-\lambda/z_s}{1+\lambda}. \label{eq:bias}
\end{equation}
It tends to $g$ as $\lambda\to0$ with $z_s$ fixed and to $-1/z_s$ as $\lambda\to\infty$. For $g\le0$ it is negative for every $\lambda>0$, and for $g>0$ its sign is correct only if $\lambda<gz_s$.
\end{proposition}
\begin{proof}
The coefficients of $\sigma_\varepsilon^2$ in \eqref{eq:moments} are proportional to $z_s^2$, $1$ and $-z_s$, which gives \eqref{eq:src2}. Division of the moments gives \eqref{eq:bias}.
\end{proof}

In normalized units, with $z'=z_s/Z_0$, the regression slope is $(\kappa-\lambda/z')/(1+\lambda)$. At a stiff bus $z'$ is small, and the slope can have the wrong sign even when supply-side excitation accounts for most of the voltage variance. A negative slope in ordinary 5-minute fluctuations is therefore not evidence of a constant-power load.

\subsection{Instrumental-Variable Estimator}
Theorem~\ref{thm:vr} requires equal demand variance in the two sets. A form that relaxes this requirement uses the direction of a load tap changer step. Let $\mathcal E$ denote intervals that contain an isolated step.
\begin{proposition}[Tap-step estimator]\label{prop:iv}
With step direction $\zeta_k=\sgn(\delta E_k)$, the IV estimator
\begin{equation}
\hat g_{\mathrm{IV}}=\frac{\sum_{k\in\mathcal E}\zeta_k\,\delta I_k}{\sum_{k\in\mathcal E}\zeta_k\,\delta V_k} \label{eq:iv}
\end{equation}
has probability limit
\begin{equation}
\operatorname{plim}\hat g_{\mathrm{IV}}=\frac{g\,a+\mu}{a-z_s\,\mu},\quad a=\E[\zeta\delta E],\ \ \mu=\E[\zeta\varepsilon]. \label{eq:ivbias}
\end{equation}
It is consistent for $g$ if $\mu=0$ and is biased upward if $0<\mu<a/z_s$.
\end{proposition}
\begin{proof}
Multiply \eqref{eq:solve} by $\zeta$ and take expectations. The error is $\mu(1+z_sg)/(a-z_s\mu)$, which is positive under the stated condition.
\end{proof}

Replacing $\delta I$ by $\delta P/P_0$ and $\delta V$ by $\delta V/V_0$ in \eqref{eq:iv} gives $\CVR_P$ directly. In practice $\zeta_k$ is the sign of the measured step, which is valid when the step is much larger than the voltage change caused by demand in the same interval. Ordinary least squares on the same intervals is subject to errors in variables \cite{fuller1987}, since $\delta V$ contains the term $-z_s\varepsilon$. For the same reason, events should not be selected by a threshold close to the step size. Such a rule favors intervals in which demand moved the voltage in the direction of the step and biases the estimate downward.

An LTC under automatic control raises its tap after load growth has depressed the voltage and lowers it after load has fallen. If load growth continues in the interval of the step, then $\mu>0$. A step scheduled independently of the load gives $\mu=0$ by design. The scheduled tests are therefore the reference against which estimates from automatic steps are judged.

\section{Real-Time Estimation and Forecast}
Log-increments $\Delta x_k=\ln x_k-\ln x_{k-1}$ remove the daily cycle, and the correction $\Delta\tilde x_k=\Delta x_k-\frac12(\Delta x_{k-1}+\Delta x_{k+1})$ removes local drift at the cost of one interval of latency. An automatic-tap event satisfies $\theta_{\min}\le|\Delta v_k|\le\theta_{\max}$ with quiet neighbors ($|\Delta v_{k\pm1}|<\theta_{\min}$), where $\theta_{\min}=0.4\,\%$ and $\theta_{\max}=2\,\%$. The passive estimate applies \eqref{eq:iv} recursively to these events, as in Algorithm~\ref{alg:rt}, with separate recursions for four 6-h bins $h$, forgetting factor $\gamma$ and an initial weight of $w_0$ events of median size $\bar m$. A scheduled test $j$ supplies an estimate $C_j$ from its reduction and restoration steps. The operating estimate $\widehat{\CVR}_P$ is the mean of the tests in the preceding $T_w$ days. If there are none, the passive estimate is used. The forecast for a commanded reduction $u$ is
\begin{equation}
\Delta\hat P(t)=\widehat{\CVR}_P(t)\,P(t)\,u(t),\quad u(t)\le\frac{V(t)-V_{\min}}{V(t)}. \label{eq:dP}
\end{equation}

\begin{algorithm}[t]
\caption{Recursive estimation and forecast}\label{alg:rt}
\begin{algorithmic}[1]
\Require prior $c_0$, weight $w_0$, forgetting $\gamma$, window $T_w$
\State $S_{x,h}\gets w_0\bar m$, $S_{xy,h}\gets c_0 S_{x,h}$ for each bin $h$
\For{each new 5-min record $k+1$}
 \State Compute $\Delta\tilde v_k,\ \Delta\tilde p_k$; $h\gets$ time-of-day bin of $k$
 \If{$k$ completes scheduled test $j$}
  \State Store $C_j$ from \eqref{eq:iv} over its two steps
 \ElsIf{$k$ is an automatic-tap event}
  \State $S_{x,h}\gets\gamma S_{x,h}+|\Delta\tilde v_k|$
  \State $S_{xy,h}\gets\gamma S_{xy,h}+\sgn(\Delta\tilde v_k)\Delta\tilde p_k$
 \EndIf
 \State $\widehat{\CVR}_P\gets$ mean of $C_j$ in last $T_w$ days, or $S_{xy,h}/S_{x,h}$ if none
 \State $\hat\kappa_p\gets\widehat{\CVR}_P-1$; classify by Theorem~\ref{thm:class}
 \State $\Delta\hat P\gets\widehat{\CVR}_P\,P_{k}\,u_k$ from \eqref{eq:dP}
\EndFor
\end{algorithmic}
\end{algorithm}

\section{Case Study}
\subsection{Data and Scheduled Tests}
The data were provided by a utility provider affiliated with the Grid-Connected Advanced Power Electronic Systems (GRAPES) Center. An SEL-734P revenue meter \cite{sel734} on a distribution substation bus recorded end-of-interval values every 300\,s from 1 April to 30 June. All 26\,208 records are present, and none carries a fault or missing-data status. The mean voltage was 7.386\,kV line-to-neutral (123.1\,V on a 120-V base). Real power ranged from 3.49 to 11.37\,MW with a mean of 6.23\,MW. The mean power factor was 0.97, and reactive power was exported in 91\,\% of intervals, consistent with feeder capacitor banks. The product $3VI$ agrees with the recorded $S$ to within 0.2\,\% (one standard deviation). The meter reported $Q=0$ in 4.8\,\% of intervals, so test results for the CVR factor are based on $P$ alone.

\begin{figure}[t]
\centering
\includegraphics[width=\columnwidth]{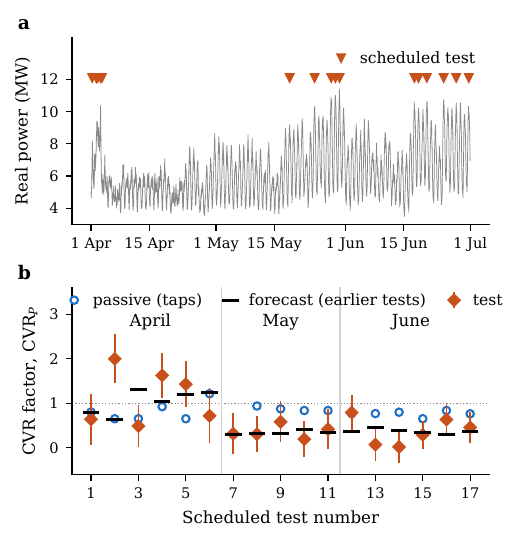}
\caption{(a) Bus real power, April to June, with the scheduled tests marked. (b) CVR factor measured in each test ($\pm1$ standard error), the passive estimate just before the test, and the operating estimate from tests in the preceding 30 days. Dotted line: constant-current load.}
\label{fig:tests}
\end{figure}

On 17 occasions the substation LTC was used to lower the bus voltage from about 7.36 to 7.06\,kV for 0.75 to 2.5\,h (Table~\ref{tab:tests}, Fig.~\ref{fig:tests}). Six tests took place on 1--3 April, four of them in the morning. The eleven tests in May and June all began between 14:35 and 16:15. Repeated start times (06:30, 14:35 and 15:35) indicate that the tests followed a schedule and not the load. The test windows are excluded from the baselines and from the automatic-tap event set.

\begin{table}[t]
\centering
\caption{Scheduled Voltage-Reduction Tests}
\label{tab:tests}
\footnotesize\setlength{\tabcolsep}{2.1pt}
\begin{tabular}{@{}lccccccc@{}}
\toprule
Date & Window & $u$ (\%) & $P_0$ (MW) & $\hat\kappa_I$ & $C_j$ (s.e.) & Pass. & Oper.\\
\midrule
1 Apr & 06:30--07:50 & 3.9 & 7.5 & $-0.36$ & 0.64 (0.57) & 0.80 & 0.80\\
2 Apr & 06:30--07:50 & 4.0 & 8.3 & 0.70 & 1.99 (0.55) & 0.65 & 0.64\\
2 Apr & 08:10--08:55 & 4.6 & 8.6 & $-0.59$ & 0.49 (0.47) & 0.65 & 1.32\\
2 Apr & 14:35--16:45 & 4.2 & 8.9 & 0.60 & 1.62 (0.51) & 0.92 & 1.04\\
3 Apr & 06:30--07:50 & 4.3 & 10.1 & 0.40 & 1.43 (0.51) & 0.65 & 1.19\\
3 Apr & 15:05--16:50 & 3.5 & 5.4 & 0.06 & 0.72 (0.62) & 1.21 & 1.23\\
\midrule
18 May & 16:15--18:35 & 3.7 & 9.1 & $-0.66$ & 0.32 (0.47) & 0.30 & 0.30\\
24 May & 15:35--17:55 & 4.1 & 10.2 & $-0.24$ & 0.30 (0.41) & 0.94 & 0.32\\
28 May & 15:35--17:45 & 3.7 & 10.7 & $-0.50$ & 0.58 (0.46) & 0.87 & 0.31\\
29 May & 15:35--17:55 & 4.2 & 10.8 & $-0.91$ & 0.19 (0.40) & 0.83 & 0.40\\
30 May & 15:35--17:40 & 3.8 & 11.1 & $-0.62$ & 0.41 (0.45) & 0.83 & 0.35\\
17 Jun & 14:55--16:55 & 3.7 & 10.4 & $-0.44$ & 0.79 (0.39) & 0.77 & 0.36\\
18 Jun & 14:35--16:55 & 4.0 & 10.0 & $-1.06$ & 0.07 (0.36) & 0.77 & 0.46\\
20 Jun & 14:35--16:00 & 4.1 & 10.4 & $-1.10$ & 0.02 (0.36) & 0.80 & 0.39\\
24 Jun & 15:25--17:55 & 4.4 & 10.7 & $-0.75$ & 0.29 (0.31) & 0.65 & 0.34\\
27 Jun & 15:35--17:45 & 4.1 & 10.4 & $-0.47$ & 0.63 (0.34) & 0.84 & 0.29\\
30 Jun & 16:15--18:15 & 4.1 & 10.1 & $-0.72$ & 0.46 (0.35) & 0.76 & 0.36\\
\bottomrule
\multicolumn{8}{@{}p{0.97\columnwidth}@{}}{\scriptsize $u$: voltage step. $P_0$: load before the test. Pass., Oper.: passive and operating estimates of $\CVR_P$ before the test. Standard errors (s.e.) are from quiet intervals in the same month and at similar hours.}
\end{tabular}
\end{table}

\subsection{Demand-Driven Fluctuations}\label{sec:quiet}
Table~\ref{tab:est} first gives the results of applying the variance ratio to ordinary fluctuations about the slot-mean profile of each month. The slopes are negative in every month and imply values of $\CVR_P$ between $-10.7$ and $-1.4$, outside the range in Theorem~\ref{thm:class}. The signed ratio of standard deviations is between $-0.59$ and $-0.73\,\Omega$, compared with a static load impedance of 23 to $30\,\Omega$. If the test windows are retained, the May values are a slope of $-6.15$, an impedance of $-1.03\,\Omega$ and an implied $\CVR_P$ of $-5.3$. The larger magnitude arises because the tests lowered the voltage at times of high load, which adds a negative covariance unrelated to load sensitivity.

\begin{figure}[t]
\centering
\includegraphics[width=\columnwidth]{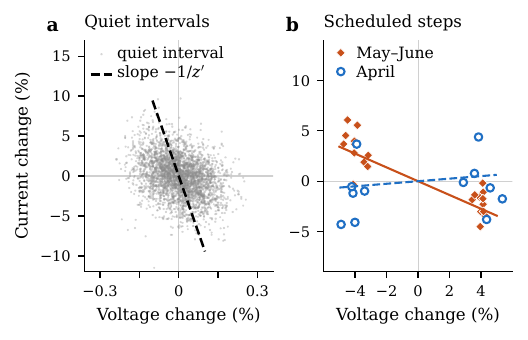}
\caption{Drift-corrected increments of current against voltage. (a) Quiet intervals (one in five shown) and the source line for $z'=0.0106$. (b) Steps of the scheduled tests with IV slopes of $-0.69$ for May and June (solid) and $0.13$ for April (dashed).}
\label{fig:slopes}
\end{figure}

These results are explained by Proposition~\ref{prop:src}. Fig.~\ref{fig:slopes}(a) shows drift-corrected increments in 17\,010 quiet intervals, in which no tap step occurs. The regression of voltage on current gives $z'=0.0106$ (95\,\% interval 0.0098--0.0114), or about $0.27\,\Omega$ at the mean load. It is nearly the same for small and large demand changes, as expected of a network property. The signed ratios in Table~\ref{tab:est} are larger in magnitude because transmission voltage changes also contribute to $\Sigma_{VV}$. A typical 2.5\,\% demand change alters the voltage by 0.03\,\%, about one twentieth of a tap step, which supports the use of the measured step sign in \eqref{eq:iv}.

\begin{table}[t]
\centering
\caption{Load Slope and CVR Factor Estimates by Month (95\,\% Intervals in Parentheses)}
\label{tab:est}
\footnotesize\setlength{\tabcolsep}{2.5pt}
\begin{tabular}{@{}lccc@{}}
\toprule
 & April & May & June\\
\midrule
\multicolumn{4}{@{}l}{\textit{Fluctuations about slot mean, tests excluded}}\\
Slope of $\delta i$ on $\delta v$ & $-11.3$ & $-3.55$ & $-1.92$\\
Signed ratio $\hat Z$ ($\Omega$) & $-0.73$ & $-0.59$ & $-0.63$\\
Implied $\CVR_P$ & $-10.7$ & $-3.1$ & $-1.4$\\
\midrule
\multicolumn{4}{@{}l}{\textit{Scheduled tests}}\\
$\kappa_I$, variance ratio & 0.00 & $-0.43$ & $-0.70$\\
 & (0.00, 0.19) & ($-0.74$, 0.00) & ($-0.90$, $-0.44$)\\
$\kappa_I$, covariance ratio & 0.12 & $-0.59$ & $-0.76$\\
 & ($-0.29$, 0.53) & ($-0.80$, $-0.37$) & ($-0.96$, $-0.56$)\\
$\kappa_I$, IV & 0.13 & $-0.59$ & $-0.76$\\
 & ($-0.42$, 0.68) & ($-0.89$, $-0.28$) & ($-1.05$, $-0.46$)\\
$\CVR_P$, IV & 1.15 & 0.36 & 0.37\\
 & (0.50, 1.79) & (0.18, 0.54) & (0.05, 0.70)\\
\midrule
\multicolumn{4}{@{}l}{\textit{Automatic tap steps}}\\
Number of steps & 214 & 420 & 218\\
$\CVR_P$, IV & 0.16 & 0.97 & 0.46\\
 & ($-0.46$, 0.84) & (0.55, 1.38) & ($-0.04$, 0.98)\\
\bottomrule
\multicolumn{4}{@{}p{0.97\columnwidth}@{}}{\scriptsize IV intervals for tests: Student $t$ over tests. Others: bootstrap over tests or steps. The April variance ratio is zero because the current variance did not increase; its interval refers to magnitude.}
\end{tabular}
\end{table}

\subsection{Scheduled Tests}
The scheduled steps satisfy the condition of Theorem~\ref{thm:vr}. The increments $\Delta\Sigma$ are taken between the 34 test steps and quiet intervals of the same months and hours. For the eleven tests in May and June, the root-mean-square voltage increment is 4.0\,\% and the current increment 2.4\,\%. The variance ratio gives $\kappa_I=-0.61$ (95\,\% interval $-0.77$ to $-0.38$), the covariance ratio $-0.69$ and the mean IV slope $-0.68$ ($-0.86$ to $-0.50$). With $Z_0=15.6\,\Omega$ before these tests, the variance-ratio impedance is $-26\,\Omega$, against $-15.6\,\Omega$ for a constant-power load. The load therefore falls in the third class of Theorem~\ref{thm:class}. The increase in current at each voltage reduction is visible in Fig.~\ref{fig:slopes}(b).

The CVR factor measured from $P$ averages 0.37 in May and June (0.21--0.53). The eleven values are consistent with a single factor given their standard errors (heterogeneity $p=0.95$). The six April tests average 1.15, and their current variance does not increase measurably, so $|Z_d|$ is unbounded within the resolution of the data. This is the constant-current case, although the interval also admits moderate positive or negative slopes. The difference between the two periods is unlikely to be due to chance (exact permutation $p=0.002$). The three highest April values, 1.4 to 2.0, occurred on 2 and 3 April at loads of 8 to 10\,MW, compared with an April mean of 5.4\,MW. This pattern is consistent with resistive electric heating in cold weather and with air-conditioning load in May and June, but end-use and temperature data were not available to confirm it.

Two checks were made of the May and June results. First, the load during each window was compared with the monthly non-test profile scaled to the hours before and after the test. This estimator uses the full window and not the steps. It also gives a mean factor of 0.37, with a mean reduction of 0.16\,MW against 0.15\,MW from the steps, so there is no indication that the response decayed within the test. Second, the same calculation on 50 non-test days gave a mean of 0.00\,MW and a standard deviation of 0.16\,MW. Fewer than 0.1\,\% of random eleven-day averages reached the measured value. The noise in a single window is as large as the effect, so single tests should not be interpreted individually. In April the morning load profile varied too much between days for the window estimator to be useful.

\subsection{Automatic Tap Steps}
The detector finds 852 isolated steps outside the test windows, with a median size of 0.56\,\%. Their direction follows the load. The load change over the preceding 30 minutes, signed by the step direction, averages 3.3\,\%. Without drift correction the pooled estimate of $\CVR_P$ is 1.79, and with correction it is 0.64 (0.35--0.94). Retaining only steps of at least 0.6\,\% lowers it to 0.22, in the direction expected from the selection effect described in Section~III.

The passive estimates do not follow the test results. In May and June the passive estimate for the time of day exceeded the test value by 0.39 on average (0.21--0.58), which agrees in sign with \eqref{eq:ivbias}. In April it was lower by 0.33 ($-1.08$ to 0.41). Automatic steps were thus too small, and too closely tied to load, to give a reliable seasonal factor.

\subsection{Forecast of Megawatt Reduction}
Each test was predicted using only data recorded before it. Table~\ref{tab:fc} compares the predictors, with $c_0=0.8$, $w_0=30$, $\gamma=0.99$ and $T_w=30$ days. In April, when few earlier measurements existed, no predictor was clearly better than another. In May and June the fixed factor and the passive estimates predicted about twice the measured reduction. Forecasts from tests in the preceding 30 days averaged 0.15\,MW, equal to the measured mean, and halved the mean absolute error. Against the independent window measurement the errors were 0.06\,MW for this predictor and 0.17\,MW for the fixed factor. For the ten tests from 24 May the improvement over the fixed factor has a paired $p$-value of 0.06.

The length of the averaging window is important because the load class changed. Results are nearly unchanged for $T_w$ between 14 and 45 days, while a 60-day window, which carries April tests into May, doubles the error. The value of 30 days was chosen after inspection of these data and should be confirmed elsewhere. Correction of the passive estimate by its average earlier error, an alternative form of calibration, did not perform well because the error changed sign between April and May.

\begin{table}[t]
\centering
\caption{Forecasts Using Earlier Data Only (Measured Means: April 0.40\,MW, May--June 0.15\,MW)}
\label{tab:fc}
\footnotesize\setlength{\tabcolsep}{3pt}
\begin{tabular}{@{}lccccc@{}}
\toprule
 & \multicolumn{2}{c}{April (6)} & \multicolumn{3}{c}{May--June (11)}\\
\cmidrule(lr){2-3}\cmidrule(l){4-6}
Predictor & Mean & MAE & Mean & MAE & RMSE\\
 & (MW) & (MW) & (MW) & (MW) & ($\CVR_P$)\\
\midrule
Fixed factor of 0.8 & 0.27 & 0.19 & 0.33 & 0.18 & 0.49\\
Passive, all hours pooled & 0.37 & 0.19 & 0.34 & 0.22 & 0.61\\
Passive, time-of-day bin & 0.26 & 0.21 & 0.32 & 0.17 & 0.47\\
Passive, corrected by earlier error & 0.36 & 0.22 & 0.34 & 0.19 & 0.53\\
Mean of all earlier tests & 0.35 & 0.21 & 0.34 & 0.19 & 0.54\\
Most recent test & 0.40 & 0.29 & 0.16 & 0.12 & 0.35\\
Tests in preceding 30 days & 0.35 & 0.21 & 0.15 & 0.08 & 0.26\\
\bottomrule
\end{tabular}
\end{table}

\begin{figure}[t]
\centering
\includegraphics[width=\columnwidth]{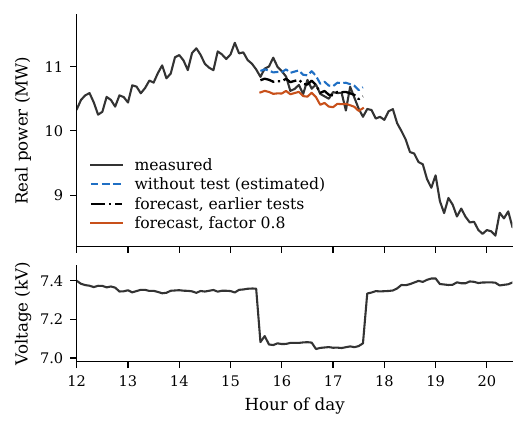}
\caption{Test of 30 May. Top: measured demand, estimated demand without the test (non-test profile scaled to the adjacent hours), and forecasts from earlier tests ($\CVR_P=0.35$) and a fixed factor of 0.8. Bottom: bus voltage.}
\label{fig:day}
\end{figure}

Table~\ref{tab:mw} applies \eqref{eq:dP} at the peak of each month with the factor measured in that season. The 116-V case assumes that power-electronic regulators hold the customer voltage at the target. It neglects feeder voltage drop and is therefore an upper estimate. A 4\,\% reduction yields 0.48\,MW at the April peak, which occurred on a morning with a test, and 0.16 to 0.17\,MW at the higher peaks of May and June. A fixed factor of 0.8 would understate the first by about 30\,\% and overstate the others by a factor of about two. Fig.~\ref{fig:day} shows the test that began 30 minutes after the three-month peak on 30 May. The estimated reduction averaged 0.15\,MW, against forecasts of 0.14\,MW from earlier tests and 0.33\,MW with the fixed factor.

\begin{table}[t]
\centering
\caption{Forecast Reduction at the Monthly Peak in MW (95\,\% Interval of the Seasonal Factor in Parentheses)}
\label{tab:mw}
\footnotesize\setlength{\tabcolsep}{3pt}
\begin{tabular}{@{}lccc@{}}
\toprule
 & 3 April, 06:05 & 30 May, 15:05 & 24 June, 15:15\\
\midrule
Peak load (MW) & 10.37 & 11.37 & 10.74\\
$\CVR_P$ from tests & 1.15 & 0.37 & 0.37\\
$u=2.5\,\%$ & 0.30 (0.13--0.47) & 0.10 (0.06--0.15) & 0.10 (0.06--0.14)\\
$u=4\,\%$ & 0.48 (0.21--0.74) & 0.17 (0.09--0.24) & 0.16 (0.09--0.23)\\
116-V target & 0.57 (0.25--0.89) & 0.22 (0.12--0.31) & 0.23 (0.13--0.33)\\
$u=4\,\%$, factor 0.8 & 0.33 & 0.36 & 0.34\\
\bottomrule
\end{tabular}
\end{table}

\section{Discussion}
The variance ratio is a valid estimate of load impedance only when the source of the variation is known. The precision of the IV estimate scales as $\sigma_\eta/(a\sqrt n)$ for $n$ steps of size $a$ and interval demand noise $\sigma_\eta$. With the May and June value of $\sigma_\eta=2.2\,\%$, a standard error of 0.1 requires about 30 steps of 4\,\%, or 15 tests. Steps of 1\,\% would require about 470. Power-electronic regulators could supply many small scheduled steps at all hours without changing the substation voltage. The noise level at an individual transformer has to be measured separately.

Several limitations apply. The data cover one substation over three months. The April tests fall within three days, and time of day, temperature and season cannot be separated in the comparison with May and June. The numerical factors should not be transferred to other feeders without local tests. The ZIP model is static, and 5-minute data do not resolve motor dynamics or slow thermostatic recovery. The reduction is estimated during the tests, and any payback after voltage is restored is not included. Distributed PV was not metered separately. On feeders with high PV output, $P$ in \eqref{eq:dP} should be the native load, and a PV inventory of the type in \cite{s3former,solarformer} could support that correction. For planning use, the seasonal factor and its uncertainty can be entered as a dispatchable demand resource alongside GETs and the expansion options considered in \cite{ahanch2023,ahanch2024,ahanch2025,ahanch2026}.

\section{Conclusion}
For a ZIP load, the CVR factor equals one plus the normalized slope of current against voltage, whose sign separates impedance, constant-current and constant-power behavior. The ratio of voltage variance to current variance gives the load impedance when the source drives the variation and the negative of the source impedance when demand does. In three months of substation data, scheduled tap changes identified a load near constant current in early April ($\CVR_P=1.15$) and one with negative incremental impedance in May and June ($\CVR_P=0.37$). Estimates from automatic tap steps did not reproduce these values. Forecasts based on tests in the preceding 30 days matched the mean reduction measured in May and June, whereas a fixed factor of 0.8 overstated it by a factor of two. Forecasts should therefore be calibrated with scheduled tests that are repeated as the load composition changes. Ongoing work is underway to confirm the results for another substation. Software analysis tools developed from this research are available at the Author's Github site.

\section*{Acknowledgment}
The authors thank the utility provider affiliated with the GRAPES Center for supplying the substation measurement data.

The authors used Claude (Claude Opus 5.6, Anthropic), a generative artificial intelligence system, in preparing this article. The system was used to edit text in all sections. Claude (Anthropic) was also used to check the validity of the derivations and proofs in Sections~II and~III, and to transcribe a sketch of Fig.~\ref{fig:oneline}. The measurement data were not generated nor altered by the system. The authors take full responsibility for the content of the article.

\end{document}